\ifdefined\TITTwoColumn
  \documentclass[10pt,journal,twoside,letterpaper]{IEEEtran}
\else
  \documentclass[12pt,journal,onecolumn,draftclsnofoot,letterpaper]{IEEEtran}
\fi
\usepackage{amsmath,amssymb}
\usepackage{cite}
\usepackage{braket}
\usepackage{url}
\usepackage{aliascnt}
\usepackage[capitalize]{cleveref}

\newtheorem{theorem}{Theorem}

\newaliascnt{lemma}{theorem}
\newtheorem{lemma}[lemma]{Lemma}
\aliascntresetthe{lemma}
\crefname{lemma}{Lemma}{Lemmas}

\newaliascnt{proposition}{theorem}
\newtheorem{proposition}[proposition]{Proposition}
\aliascntresetthe{proposition}
\crefname{proposition}{Proposition}{Propositions}

\newaliascnt{corollary}{theorem}
\newtheorem{corollary}[corollary]{Corollary}
\aliascntresetthe{corollary}
\crefname{corollary}{Corollary}{Corollaries}

\newaliascnt{conjecture}{theorem}
\newtheorem{conjecture}[conjecture]{Conjecture}
\aliascntresetthe{conjecture}
\crefname{conjecture}{Conjecture}{Conjectures}

\newcommand{\Tr}{\operatorname{Tr}}
\newcommand{\rk}{\operatorname{rank}}
\newcommand{\ran}{\operatorname{ran}}

\newcommand{\trnorm}[1]{\lVert #1\rVert_1}

\newcommand{\F}{\mathbb{F}}

\newcommand{\R}{\mathbb{R}}
\newcommand{\C}{\mathbb{C}}
\newcommand{\N}{\mathbb{N}}

\newcommand{\cH}{\mathcal{H}}

\begin{document}
\title{Entanglement-assisted Shannon capacity can be smaller than the Lov\'asz theta function}
\author{Yinan~Li%
\thanks{The author is with the School of Artificial Intelligence, the Hubei Center for Applied Mathematics, and the Hubei Key Laboratory of Computational Science, Wuhan University, Wuhan 430072, China (e-mail: Yinan.Li@whu.edu.cn).}
\thanks{This work was supported by the National Key Research and Development Program of China under Grant 2024YFE0102500, the Fundamental Research Funds for the Central Universities under Grant 2042025kf0023, the National Natural Science Foundation of China under Grants 62302346 and 12622127, and the Natural Science Foundation of Hubei Province under Grant 2024AFA045.}%
}

\maketitle

\begin{abstract}
Whether the entanglement-assisted Shannon capacity $\Theta_*(G)$ of every graph $G$ equals its Lov\'asz theta function $\vartheta(G)$ has been a long-standing open problem in quantum zero-error information theory. We resolve this problem in the negative by introducing a new upper bound $O(G)$ on $\Theta_*(G)$. Using Hermitian fitting matrices, we upper bound $O(G)$ on the McLaughlin graph and on the point graphs of the classical generalized quadrangles $Q^-(5,q)$ for prime powers $q\geq 3$, proving that $\Theta_*(G)\leq O(G)<\vartheta(G)$ for all of these graphs. As consequences, $\Theta_*$ is strictly supermultiplicative under the strong product, and $O$ is incomparable with $\vartheta$. We also show that replacing the trace norm in $O(G)$ by matrix rank recovers the complex fractional Haemers bound, while replacing it by the $p$th power of the Schatten $p$-norm ($1\leq p<\infty$) yields a family $O_p(G)$ containing uncountably many distinct upper bounds on $\Theta_*(G)$.
\end{abstract}


\section{Introduction}
\label{sec:introduction}

Given a noisy classical channel, how many messages can it send with zero error? Such a question was studied by Shannon in 1956~\cite{MR0089131}. By introducing the confusability graph of the noisy classical channel, Shannon characterized the one-shot and asymptotic zero-error capacities of the classical channel by the independence number $\alpha(G)$ and Shannon capacity $\Theta(G)$, respectively, where $G$ is the confusability graph of the given classical channel. Since then, estimating the Shannon capacity of graphs has been one of the central problems in combinatorics and information theory. 

Deciding whether $\alpha(G)\geq k$ is NP-complete~\cite{MR0378476}, and the Shannon capacity is not even known to be a computable function. A natural approach to study the Shannon capacity is to construct graph parameters that are upper bounds on the Shannon capacity. 
Shannon computed the Shannon capacities of graphs with at most $5$ vertices, except the $5$-cycle graph $C_5$. To estimate $\Theta(C_5)$, Lov\'asz introduced the celebrated Lov\'asz theta function $\vartheta(G)$ as an upper bound on $\Theta(G)$, which settled $\Theta(C_5)=\sqrt{5}$~\cite{lovasz1979shannon}. Although Lov\'asz asked whether $\Theta(G)=\vartheta(G)$ for every graph $G$, Haemers answered this in the negative by introducing, via graph fitting matrices, another upper bound on the Shannon capacity, now known as the Haemers bound $\cH(G)$~\cite{haemers1979some,haemers1981upper}. For the complement of the Schl\"{a}fli graph, its Haemers bound is strictly smaller than its Lov\'asz
theta function. Until now, the Lov\'asz theta function and a fractional version of the Haemers bound~\cite{blasiak2013graph,bukh2018fractional} remain among the strongest upper bounds on the Shannon capacity.

Quantum teleportation allows a sender to transmit an unknown quantum state to a receiver using preshared entanglement and a noiseless classical channel~\cite{bennett1993teleporting}. Since then, whether quantum entanglement can be utilized to improve communication capabilities has been a central problem in quantum information science. Although entanglement cannot increase the ordinary capacity of classical channels~\cite{bennett2002entanglement}, both the one-shot and asymptotic zero-error capacities can be increased by allowing a shared entangled state between the sender and receiver~\cite{cubitt2010improving,Leung2012,Briet19227}. 

Similar to the unassisted setting, the entanglement-assisted one-shot and asymptotic zero-error capacities of the classical channel are determined by the entanglement-assisted independence number $\alpha_*(G)$ and Shannon capacity $\Theta_*(G)$ of the confusability graph $G$. In particular, there exist graphs $G$ such that $\alpha(G)<\alpha_*(G)$ and $\Theta(G)<\Theta_*(G)$~\cite{cubitt2010improving,Leung2012,Briet19227}. On the other hand, it was known that the Lov\'asz theta function still upper bounds the entanglement-assisted Shannon capacity~\cite{Beigi2010,duan2013}. Although we can construct graphs $G$ such that $\alpha_*(G)<\vartheta(G)$~\cite{cubitt2014bounds}, whether $\Theta_*(G)$ and $\vartheta(G)$ are always the same is a long-standing open question in quantum zero-error information theory~\cite{cubitt2010improving,Beigi2010,Leung2012,6466384,cubitt2014bounds}:
\begin{conjecture}\label{conj:open}
  For any graph $G$, $\Theta_*(G)=\vartheta(G)$.
\end{conjecture}

Several attempts have been made towards tackling this open question. A remarkable line of work focuses on the entanglement-assisted zero-error capacities of quantum channels, where noncommutative generalizations of graphs, Shannon capacities and Lov\'asz theta functions have been introduced~\cite{duan2013,duan2016nosignalling,boreland2021sandwich,boreland2022information}. Wang and Duan constructed explicit noncommutative graphs whose noncommutative entanglement-assisted Shannon capacities are strictly smaller than the noncommutative Lov\'asz theta function~\cite{WD18}, disproving the quantum version of the above conjecture. By investigating the no-signaling-assisted zero-error capacities and simulation cost of classical-quantum channels, Duan and Winter obtained the first information-theoretic interpretation of the Lov\'asz theta function~\cite{duan2016nosignalling}.   


Recently, Mghirbi and Douglas investigated several other graph parameters introduced in~\cite{duan2016nosignalling}, including the Holevo capacities and the no-signaling-assisted simulation cost  of graphs. Motivated by a min-relative entropy formulation of the Lov\'asz theta function due to Schrijver (see~\cite{dalai2013lower}), these graph parameters can be equivalently formulated as graph-constrained optimization problems on the Petz--R\'enyi divergence~\cite{mghirbi2026renyi}.

Motivated by these new entropic formulations, we reformulate the no-signaling-assisted simulation cost as a Schatten $1$-norm minimization problem over positive semidefinite matrices with graph constraints. By relaxing the positive semidefiniteness to the requirement of being only Hermitian, we derive a new graph parameter named $O(G)$. Surprisingly, we prove that $O(G)$ still bounds the entanglement-assisted Shannon capacity. Utilizing the graph fitting matrices introduced during the study of the Haemers bound~\cite{haemers1981upper,bukh2018fractional}, we show that when $G$ is the McLaughlin graph~\cite{mclaughlin1969simple} or the point graph of a generalized quadrangle~\cite{tits1959trialite}, $\Theta_*(G)\leq O(G)<\vartheta(G)$. These instances disprove~\cref{conj:open}. 

Besides the separation results, we prove that the new graph parameter $O(G)$ is multiplicative under the strong graph product, additive under the disjoint union, normalized on the edgeless graphs $\overline{K}_m$ for $m\in\N$ and monotone with respect to the entanglement-assisted cohomomorphism preorder~\cite{cubitt2014bounds} (see also~\cite{li2021quantum}).
Moreover, we obtain an infinite family of upper bounds on the entanglement-assisted Shannon capacity by replacing the Schatten $1$-norm minimization by minimizing the $p$th power of the Schatten $p$-norm for $p\in[1,\infty)$. In particular, if we replace the Schatten $1$-norm minimization by rank minimization, we recover the fractional Haemers bound over the complex numbers.

The rest of this paper is organized as follows: In~\cref{sec:preliminaries}, we introduce notation and related results from the literature; in~\cref{sec:results}, we define the graph parameter $O(G)$, prove that it upper bounds the entanglement-assisted Shannon capacity, and show that its rank analogue recovers the complex fractional Haemers bound; in~\cref{sec:separating_the_entanglement_assisted_shannon_capacities_with_the_lov_asz_theta_function}, we use $O(G)$ to separate the entanglement-assisted Shannon capacity and the Lov\'asz theta function; in~\cref{sec:an_infinite_family_of_upper_bounds_on_theta_}, we introduce Schatten $p$-norm versions of $O(G)$ for $p\in[1,\infty)$.

\section{Preliminaries}
\label{sec:preliminaries}
\paragraph{Matrices and Norms} For any $d \in \N$, let $[d]:=\{1,\dots,d\}$. For any $d_1,d_2\in\N$ and any field $\F$, let $M(d_1\times d_2, \F)$ be the space of~$d_1\times d_2$ matrices with coefficients in~$\F$. When $d_1=d_2=d$, we use $M(d,\F)$ as an abbreviation for $M(d\times d,\F)$.
For $A \in M(d_1\times d_2, \F)$, let $A^T\in M(d_2\times d_1,\F)$ be its transpose and $A^\dagger$ be its complex conjugate transpose if $\F=\C$. We use $\rk(A)$ to denote the rank of $A\in M(d_1\times d_2,\F)$, $I_d \in M(d, \F)$ to denote the $d\times d$ identity matrix, $\Tr(A)$ to denote the trace of a square matrix $A\in M(d,\F)$ and $\ran A$ to denote the column space of a matrix $A$.
We say $A\in M(d,\F)$ (resp. $A\in M(d,\C)$) is symmetric (resp. Hermitian) if $A^T=A$ (resp. $A^\dagger=A$). We say a matrix $A\in M(d,\F)$ (resp. $U\in M(d,\C)$) is orthogonal (resp. unitary) if $A^TA=AA^T=I_d$ (resp. $U^\dagger U=UU^\dagger=I_d$). We say $A\in M(d,\C)$ is an (orthogonal) projection if $A^2=A=A^\dagger$.

For $\rho\in M(d,\C)$, $\rho$ is positive semidefinite (PSD) if $v^\dagger\rho v\geq 0$ for any $v\in\C^d$. Note that a PSD matrix $\rho\in M(d,\C)$ is automatically Hermitian. A PSD matrix $\rho$ is called a density matrix if $\Tr(\rho)=1$ and called positive definite if it is invertible. For a PSD matrix $\rho\in M(d,\C)$, we denote by $\Pi_\rho$ the orthogonal projection onto $\ran\rho$ (the support of $\rho$). For Hermitian matrices $A,B\in M(d,\C)$, $A\leq B$ if $B-A$ is PSD, and $A<B$ if $B-A$ is positive definite. The spectral decomposition of a Hermitian matrix $A\in M(d,\C)$ is $A=U\Lambda U^\dagger$, where $U\in M(d,\C)$ is unitary and $\Lambda\in M(d,\C)$ is a diagonal matrix whose entries are the eigenvalues $\lambda_1(A)\geq\cdots\geq\lambda_d(A)$ of $A$. Let $A_+$ (resp. $A_-$) be the positive (resp. negative) part of $A$; then we have $A=A_+-A_-$ and $|A|=A_++A_-$.

For $A\in M(d_1\times d_2,\C)$, set $k=\min\{d_1,d_2\}$ and
$|A|=(A^\dagger A)^{1/2}$. Its singular values
$s_1(A)\geq\cdots\geq s_k(A)\geq0$ are the square roots of the
$k$ largest eigenvalues of $A^\dagger A$. For real $1\leq p<\infty$,
the Schatten $p$-norm of $A$ is defined as
\begin{equation}\label{eq:schatten p norm}
  \|A\|_p=\left(\sum_{j=1}^k s_j(A)^p\right)^{1/p}
         =(\Tr|A|^p)^{1/p}.
\end{equation}
The trace, Frobenius (Hilbert--Schmidt), and operator norms are
$\|A\|_1$, $\|A\|_2$, and $\|A\|_\infty=s_1(A)$, respectively.
For vectors, we use the Euclidean norm $\|u\|_2=(u^\dagger u)^{1/2}$. Schatten $p$-norms are multiplicative under tensor products, i.e.,~$\|A\otimes B\|_p=\|A\|_p\|B\|_p$. For finite $p$, direct sums
satisfy $\|A\oplus B\|_p^p=\|A\|_p^p+\|B\|_p^p$.

Let $1\leq p,q\leq\infty$ satisfy $1/p+1/q=1$, with $1/\infty=0$.
For $A,B\in M(d_1\times d_2,\C)$, Schatten duality and
H\"older's inequality give~\cite[Sec.~1.1.3]{watrous2018theory}
\begin{equation}\label{eq:trace duality}
 \|A\|_p=\max_{\|B\|_q\leq1}|\Tr(B^\dagger A)|,\qquad
 |\Tr(B^\dagger A)|\leq\|A\|_p\|B\|_q .
\end{equation}
More generally, H\"older's inequality for Schatten norms gives $\|AB\|_p\leq\|A\|_{p_1}\|B\|_{p_2}$ for compatible matrices whenever $1\leq p,p_1,p_2\leq\infty$ satisfy $1/p=1/p_1+1/p_2$ (and iteratively for products of more factors). In particular, for compatible rectangular factors,
$\|LAR\|_p\leq\|L\|_\infty\|A\|_p\|R\|_\infty$.
In particular, for any $A\in M(d,\C)$ and any projection $L=R=Q\in M(d,\C)$,
$\|QAQ\|_p\leq\|A\|_p$. 



For any Hermitian $H$ and orthonormal vectors
$u_1,\ldots,u_r$, Ky Fan's maximum principle~\cite[Thm.~1]{fan1949weyl} gives
\begin{equation}\label{eq: ky fan maximum principle}
 \sum_{j=1}^r u_j^\dagger H u_j
 \leq\sum_{j=1}^r\lambda_j(H)\leq\Tr H_+.
\end{equation}


\paragraph{Graphs and Shannon capacities} We work with finite, simple, and nonempty undirected graphs. For a graph $G$, let $V(G)$ be its vertex set and $E(G)$ be its edge set. Let $K_m$ denote the complete graph on $m$ vertices. Write $g\simeq_G {g'}$ if $g={g'}$ or $\{g,{g'}\}\in E(G)$. The strong product $G\boxtimes H$ of two graphs $G$ and $H$ has vertex set $V(G)\times V(H)$, and two different pairs of vertices are adjacent if their coordinates are
$\simeq_G$- and $\simeq_H$-related, respectively. 

Let $\alpha_*(G)$ denote the largest number of messages that can be
sent with zero error in one use of a classical channel with
confusability graph $G$, using finite-dimensional shared entanglement.
Following~\cite[Thm.~1]{cubitt2010improving} and~\cite[Sec.~II]{Beigi2010},
an \emph{$m$-message entanglement-assisted zero-error code on $G$} is a pair
$(\rho,(\rho_i^g))$, where $\rho\in M(d,\C)$ is a positive definite density matrix and $(\rho_i^g)_{i\in[m],\,g\in V(G)}$ is a family of PSD matrices in $M(d,\C)$ satisfying
\begin{itemize}
  \item for every $i\in[m]$, $\sum_{g\in V(G)}\rho_i^g =\rho$;
  \item if $i\ne j$ and $g\simeq_G g'$, $\rho_i^g\rho_j^{g'} =0$.
\end{itemize}
In particular, $\rho$ is Bob's reduced density matrix of the shared entangled state in $\C^d\otimes\C^d$, and $\rho_i^g$ is his subnormalized state for message $i$ and channel input $g$.
Alice can realize any such code on a purification of $\rho$ using the
POVM elements $(\rho^{-1/2}\rho_i^g\rho^{-1/2})^{T}$. When $d=1$, the condition gives an ordinary zero-error code.

These conditions lead to 
the entanglement-assisted cohomomorphism preorder introduced in~\cite{cubitt2014bounds,li2021quantum}. Two graphs $G$ and $H$ satisfy $G\leq_* H$ if and only if there exist an integer $d\in\N$, a positive definite density matrix $\rho$, and PSD matrices $(\rho_g^h)_{g\in V(G),\ h\in V(H)}$ in $M(d,\C)$ satisfying:
\begin{itemize}
  \item for every $g\in V(G)$, $\sum_{h\in V(H)}\rho_g^h=\rho$;
  \item if $g\not\simeq_G g'$ and $h\simeq_H h'$, $\rho_g^h\rho_{g'}^{h'}=0$.
\end{itemize}

It is clear that an $m$-message entanglement-assisted zero-error code on $G$ exists if and only if $\overline{K}_m\leq_* G$. The entanglement-assisted independence number of $G$ is then defined as $\alpha_*(G)=
\max\{m:\overline{K}_m\leq_* G\}$. 
Tensoring codes gives supermultiplicativity of $\alpha_*$ under
the strong product. In particular, by Fekete's lemma,
\begin{equation}
 \Theta_*(G):=\lim_{n\to\infty}\alpha_*(G^{\boxtimes n})^{1/n}
 =\sup_{n\geq1}\alpha_*(G^{\boxtimes n})^{1/n}.
 \label{eq:regularization}
\end{equation}

\paragraph{Known bounds on $\Theta_*$}
A $d$-dimensional orthonormal representation of $G$ is a family of unit
vectors $(u_g)_{g\in V(G)}$ in $\R^d$ with $u_g^T u_{g'}=0$ whenever
$g\not\simeq_G g'$. The celebrated Lov\'asz theta function~\cite[Sec.~II]{lovasz1979shannon} is defined as
\begin{equation}\label{eq: lovasz theta original}
 \begin{aligned}
 \vartheta(G)&=\min_{c,\,(u_g)}\max_{g\in V(G)}\frac{1}{(c^T u_g)^2}=\min_{c,\,(u_g)}\max_{g\in V(G)}\frac{1}{\Tr(cc^T u_gu_g^T)},
 \end{aligned}
\end{equation}
where the minimization ranges over all finite dimensions $d$, unit vectors $c\in\R^d$ and $d$-dimensional orthonormal representations $(u_g)_{g\in V(G)}$. It has been shown that $\Theta_*(G)\leq\vartheta(G)$ for any graph $G$~\cite{Beigi2010,duan2013} and $\vartheta(G)\leq \vartheta(H)$ if $G\leq_* H$~\cite{cubitt2014bounds,li2021quantum}. 

By generalizing the real unit vectors to projections while preserving the same orthogonality relations, Man\v{c}inska and Roberson introduced the projective representations of graphs, which leads to the graph parameter projective rank (of the complement of a graph) $\overline{\xi}_f$~\cite{mancinska2016homomorphisms}. By allowing the real unit vectors to be arbitrary PSD matrices while preserving the same orthogonality relations, Duan and Winter connected the Lov\'asz theta function with the no-signaling-assisted zero-error capacity of classical-quantum channels, obtaining the first information-theoretic interpretation for the Lov\'asz theta function~\cite{duan2016nosignalling}.

Following Duan and Winter's result, we call a family of density matrices $(\rho_g)_{g\in V(G)}$ in $M(d,\C)$ a $d$-dimensional PSD representation of $G$ if $\Tr(\rho_g\rho_{g'})=0$ whenever $g\not\simeq_G g'$. Replacing the rank-one matrices $u_gu_g^T$ and $cc^T$ in \eqref{eq: lovasz theta original} by density matrices $\rho_g$ and
$\sigma>0$, respectively, we obtain an equivalent formulation
\[
  \vartheta(G)
  =\inf_{\sigma>0,(\rho_g)}\max_{g\in V(G)}
     \frac{1}{\Tr(\rho_g\sigma)},
\]
where the infimum ranges over all finite dimensions $d$, density matrices $\sigma\in M(d,\C)$ that are positive definite, and $d$-dimensional PSD representations $(\rho_g)_{g\in V(G)}$. The value is unchanged if each $\Tr(\rho_g\sigma)$ is
replaced by $\Tr(\Pi_{\rho_g}\sigma)$.\footnote{The equivalence
of the support-projection formulation with the vector formulation
is due to Schrijver, as reported by Dalai~\cite[Thm.~8]{dalai2013lower}.
See also~\cite[proof of Thm.~5]{duan2016nosignalling}.}


Recall that the min-relative entropy of two density matrices $\rho,\sigma\in M(d,\C)$ is defined as $D_0(\rho\Vert\sigma)=-\log_2\Tr(\Pi_\rho\sigma)$. The above discussion gives the following equivalent formulation of the Lov\'asz theta function
\begin{equation}\label{eq:lovasz min entropy}
 \log_2\vartheta(G)=\inf_{\sigma,\,(\rho_g)}\max_{g\in V(G)} D_0(\rho_g\Vert\sigma).
\end{equation}

Mghirbi and Douglas extended~\eqref{eq:lovasz min entropy} using the Petz--R\'enyi
divergence~\cite{mghirbi2026renyi}. For $\sigma>0$, set
\begin{equation}\label{eq: D_alpha}
 D_\alpha(\rho\Vert\sigma)=
 \begin{cases}
  -\log_2\Tr(\Pi_\rho\sigma),
    & \alpha=0,\\[0.5ex]
  \dfrac{\log_2\Tr(\rho^\alpha\sigma^{1-\alpha})}{\alpha-1},
    & 0<\alpha\leq2,\ \alpha\ne1,\\[0.5ex]
  \Tr[\rho(\log_2\rho-\log_2\sigma)],
    & \alpha=1.
 \end{cases}
\end{equation}
At $\alpha=1$, this is the quantum relative entropy, with
$0\log_2 0=0$. Replacing $D_0$ by $D_\alpha$ for $0\leq\alpha\leq2$ in~\eqref{eq:lovasz min entropy} gives
the R\'enyi Lov\'asz theta function~\cite[Def.~2.2]{mghirbi2026renyi},
\begin{equation}\label{eq:renyi lovasz theta}
 \log_2\vartheta_\alpha(G)
 =\inf_{\sigma,\,(\rho_g)}\,\max_{g\in V(G)}
       D_\alpha(\rho_g\Vert\sigma).
\end{equation}
The infimum ranges over all finite dimensions, positive definite density
matrices $\sigma$, and PSD representations $(\rho_g)_{g\in V(G)}$ of $G$.
It is proved that $\vartheta_\alpha$ is multiplicative
under the strong product~\cite[Thm.~A]{mghirbi2026renyi} and monotone with respect to the entanglement-assisted cohomomorphism preorder $\leq_*$~\cite[Prop.~3.3]{mghirbi2026renyi}. By the monotonicity of $D_\alpha$ with respect to $\alpha\in[0,\infty)$~\cite[Lem.~II.2]{mosonyi2011quantum}, 
\[
 \Theta_*(G)\leq\vartheta(G)=\vartheta_0(G)
 \leq\vartheta_\alpha(G)\leq\vartheta_2(G)~~\forall\ \alpha\in(0,2).
\]
Note that $\vartheta_2(G)$ equals the minimum simulation cost $\Sigma(G)$ of a confusability graph $G$~\cite{duan2016nosignalling}. We use an equivalent formulation of $\vartheta_2(G)$
from~\cite[Eq.~(11)]{mghirbi2026renyi}, which follows
from~\cite[Cor.~A.5]{hiai2011quantum}.
Fix a density matrix $\sigma>0$ and nonzero orthogonal
projections $(R_g)_{g\in V(G)}$ satisfying $R_gR_{g'}=0$ whenever $g\not\simeq_G g'$.
Let $\sigma_{g,2}=(R_g\sigma^{-1}R_g)|_{\ran R_g}$ be the compression
of $\sigma^{-1}$ to $\ran R_g$. For any density matrix $\rho_g$ supported on the range of
$R_g$, \cite[Eq.~(A.9)]{hiai2011quantum} gives
\[
 \Tr(\rho_g^2\sigma^{-1})
 =\Tr(\rho_g^2\sigma_{g,2})
 \geq \frac{1}{\Tr \sigma_{g,2}^{-1}},
\]
where the equality is attained at $\rho_g^\star=\sigma_{g,2}^{-1}/\Tr\sigma_{g,2}^{-1}$.

Every feasible family in~\eqref{eq:renyi lovasz theta} gives such projections
by setting $R_g=\Pi_{\rho_g}$ for all $g\in V(G)$. Conversely, for every such family of
projections the states $(\rho_g^\star)_{g\in V(G)}$ are feasible and attain the
individual minima of $D_2(\rho_g\Vert\sigma)$ simultaneously. Thus
\begin{equation}\label{eq:vartheta_2}
 \begin{aligned}
 \vartheta_2(G)&=\inf_{\sigma>0,\,(R_g)}\max_{g\in V(G)}\frac{1}{\Tr(\sigma_{g,2}^{-1})}=\inf_{\sigma>0,\,(R_g)}\max_{g\in V(G)}
 \frac{1}{\Tr\bigl[((R_g\sigma^{-1}R_g)|_{\ran R_g})^{-1}\bigr]},
 \end{aligned}
\end{equation}
where the infimum ranges over all finite dimensions $d$, positive definite density matrices $\sigma\in M(d,\C)$ and nonzero projections $(R_g)_{g\in V(G)}$ satisfying $R_gR_{g'}=0$ for all $g\not\simeq_G g'$.

\section{A new upper bound on entanglement-assisted capacity}
\label{sec:results}

We start by reformulating the projection formula~\eqref{eq:vartheta_2} of $\vartheta_2(G)$.
Consider a positive definite matrix $S\in M(d,\C)$ and nonzero
projections $Q_g\in M(d,\C)$ satisfying $Q_gSQ_{g'}=0$ whenever
$g\not\simeq_G g'$. Let $S_g=(Q_gSQ_g)|_{\ran Q_g}$ be the compression
of $S$ to $\ran Q_g$, so $S_gx=Q_gSx$ for $x\in\ran Q_g$.

\begin{proposition}\label{prop: fractional form of renyi lovasz}
For any nonempty graph $G$,
\begin{equation}
 \begin{aligned}
 \vartheta_2(G)&=\inf_{S>0,\,(Q_g)}\max_{g\in V(G)}
 \frac{\Tr (S)}{\Tr (S_g)}=\inf_{S>0,\,(Q_g)}\max_{g\in V(G)}\frac{\Tr (S)}{\Tr (Q_gSQ_g)},
 \end{aligned}
 \label{eq:renyi-fraction}
\end{equation}
where the infimum ranges over all finite dimensions $d$, positive definite matrices $S\in M(d,\C)$ and nonzero projections $(Q_g)_{g\in V(G)}$ in $M(d,\C)$ satisfying $Q_gSQ_{g'}=0$ whenever
$g\not\simeq_G g'$.
\end{proposition}

\begin{IEEEproof}
For a feasible pair $(S,(Q_g))$ in~\eqref{eq:renyi-fraction}, set
$\sigma=S/\Tr S$ and let $R_g$ be the projection onto
$S^{1/2}(\ran Q_g)$.
For $x\in\ran Q_g$ and $y\in\ran Q_{g'}$, the inner product of
$S^{1/2}x$ and $S^{1/2}y$ is $x^\dagger Sy$. Thus $R_gR_{g'}=0$ if
and only if $Q_gSQ_{g'}=0$.

The map $U_g=(S^{1/2}|_{\ran Q_g})S_g^{-1/2}$ is an isometry onto
$\ran R_g$, since $U_g^\dagger U_g=S_g^{-1/2}S_g S_g^{-1/2}
=I_{\ran Q_g}$. The compression of $S^{-1}$ satisfies
\begin{equation}
 U_g^\dagger\bigl((R_gS^{-1}R_g)|_{\ran R_g}\bigr)U_g=S_g^{-1}.
 \label{eq:inverse-compression}
\end{equation}
Since $\sigma^{-1}=(\Tr S)S^{-1}$, we obtain
$\Tr \sigma_{g,2}^{-1}=\Tr S_g/\Tr S$ by taking the inverse and trace
on $\ran R_g$. Thus $(\sigma,(R_g))$ is feasible in~\eqref{eq:vartheta_2}
and has the same objective value as $(S,(Q_g))$ in~\eqref{eq:renyi-fraction}.

Conversely, given a feasible pair $(\sigma,(R_g))$ in~\eqref{eq:vartheta_2},
set $S=\sigma$ and let $Q_g$ be the projection onto
$\sigma^{-1/2}(\ran R_g)$. The same calculation gives a feasible pair
in~\eqref{eq:renyi-fraction} with the same objective value. Taking the
infimum in both directions proves the equality.
\end{IEEEproof}

The matrices $S$ and $Q_gSQ_g$ in~\eqref{eq:renyi-fraction} are PSD, so
their traces equal their trace norms. We define $O(G)$ by allowing $S$
to be Hermitian in~\eqref{eq:renyi-fraction} and using trace norms:
\begin{equation}
 O(G):=\inf_{S=S^\dagger,\,(Q_g)}\max_{g\in V(G)}
 \frac{\trnorm{S}}{\trnorm{Q_gSQ_g}},
 \label{eq:bbar-fraction}
\end{equation}
where the infimum ranges over all finite dimensions $d$, Hermitian
matrices $S\in M(d,\C)$, and nonzero projections
$(Q_g)_{g\in V(G)}$ in $M(d,\C)$ with $\trnorm{Q_gSQ_g}>0$ for every $g$
and $Q_gSQ_{g'}=0$ whenever $g\not\simeq_G g'$. By definition, we immediately have $1\leq O(G)\leq\vartheta_2(G)$.

For any Hermitian $S$ and projections $(Q_g)_{g\in V(G)}$ feasible for~\eqref{eq:bbar-fraction}, set $S'=S/\min_g\trnorm{Q_gSQ_g}$. The pair $(S',(Q_g)_{g\in V(G)})$ is also feasible for~\eqref{eq:bbar-fraction} and satisfies
\begin{align*}
  \max_{g\in V(G)}\frac{\trnorm{S'}}{\trnorm{Q_gS'Q_g}}=\trnorm{S'}\quad\text{and}\quad\trnorm{Q_gS'Q_g}\geq 1
\end{align*}
for every $g\in V(G)$.
Thus, $O(G)$ can be equivalently formulated as
\begin{equation}
 \label{eq:single-letter}
 \begin{aligned}
  O(G)=\inf \quad &\trnorm{S}\\
  \text{s.t.}\quad & S=S^\dagger,~Q_g^2=Q_g=Q_g^\dagger~\forall\ g\in V(G)\\
  &Q_gSQ_{g'}=0 ~\forall\ g\not\simeq_G g',\\
  &\trnorm{Q_gSQ_g}\geq 1~\forall\ g\in V(G)
 \end{aligned}
\end{equation}

We first show that $O(G)$ is monotone with respect to the entanglement-assisted cohomomorphism preorder.
\begin{proposition}\label{thm:EA cohomomorphism of O(G)}
  For any graphs $G$ and $H$ satisfying $G\leq_* H$, we have $O(G)\leq O(H)$.
\end{proposition}

\begin{IEEEproof}
Since $G\leq_* H$, there exist an integer $d\in\N$, a positive definite density matrix $\rho\in M(d,\C)$, and PSD matrices $(\rho_g^h)_{g\in V(G),\ h\in V(H)}$ in $M(d,\C)$ such that (1) for every $g\in V(G)$, $\sum_{h\in V(H)}\rho_g^h=\rho$; and (2) if $g\not\simeq_G g'$ and $h\simeq_H h'$, $\rho_g^h\rho_{g'}^{h'}=0$.

Define $E_g^h=\rho^{-1/2}\rho_g^h\rho^{-1/2}$ for any $g\in V(G)$ and $h\in V(H)$. Then
$\sum_{h\in V(H)} E_g^h=I$ and
$E_g^h\rho E_{g'}^{h'}=0$ when $g\not\simeq_G g'$ and $h\simeq_H h'$.

Take a feasible pair $(S,(Q_h)_{h\in V(H)})$ in~\eqref{eq:single-letter} for $H$.
For each $h$, $Q_hSQ_h$ is Hermitian. Let $P_{h,+}$ (resp. $P_{h,-}$) be the projection onto the subspace spanned by the eigenvectors of $Q_hSQ_h$ with positive (resp. negative) eigenvalues. Define
\[
 X_h=\frac{1}{\trnorm{Q_hSQ_h}}(P_{h,+}-P_{h,-}).
\]
Thus, $X_h$ is supported on $\ran Q_h$, $-I\leq X_h\leq I$, and $\Tr(SX_h)=1$. In particular, $\ran X_h\subseteq\ran Q_h$ implies that $X_hSX_{h'}=0$ for all $h\not\simeq_H h'$. Set $S'=S\otimes\rho$ and $X'_g=\sum_{h\in V(H)} X_h\otimes E_g^h$ for any $g\in V(G)$.
Since $\sum_h E_g^h=I$, we have $-I\leq X'_g\leq I$ and
\[
 \Tr(S'X'_g)=\sum_h\Tr(SX_h)\Tr(\rho E_g^h)=1.
\]

For $g\not\simeq_G g'$, note that $X'_g S' X'_{g'}=\sum_{h,h'\in V(H)}(X_h S X_{h'})\otimes(E_g^h\rho E_{g'}^{h'})$.
If $h\simeq_H h'$, then $E_g^h\rho E_{g'}^{h'}=0$; if $h\not\simeq_H h'$, $X_h S X_{h'}=0$. Thus $X'_g S' X'_{g'}=0$ when $g\not\simeq_G g'$.

Let $Q_g$ be the projection onto $\ran X'_g$. Since $X'_g$
is invertible on this range, $X'_g S' X'_{g'}=0$ implies $Q_g S' Q_{g'}=0$. 
Meanwhile, since $-I\leq X'_g\leq I$, we have $\|X'_g\|_\infty\leq 1$. Then we have
\begin{align*}
  1&=\Tr(S'X'_g)=\Tr(S'Q_gX'_gQ_g)\leq \trnorm{Q_gS'Q_g}\|X'_g\|_\infty\leq \trnorm{Q_gS'Q_g}
\end{align*}
for any $g\in V(G)$, where the first inequality uses~\eqref{eq:trace duality}. Thus, $(S',(Q_g)_{g\in V(G)})$ is feasible for $G$. Since $\trnorm{S'}=\trnorm S\trnorm \rho=\trnorm S$, taking the infimum over the feasible pairs for $H$ gives $O(G)\leq O(H)$.
\end{IEEEproof}

We can also prove that the graph parameter $O(G)$ is multiplicative with respect to the graph strong product.
\begin{proposition}\label{prop:O multiplicative}
For any graphs $G$ and $H$, $O(G\boxtimes H)=O(G)O(H)$.
\end{proposition}

\begin{IEEEproof}
The proof of $O(G\boxtimes H)\leq O(G)O(H)$ is straightforward. Take feasible solutions $(S_G,(Q_g)_{g\in V(G)})$ and $(S_H,(Q_h)_{h\in V(H)})$ of $O(G)$ and $O(H)$, respectively. Let $S=S_G\otimes S_H$ and $Q_{(g,h)}=Q_g\otimes Q_h$ for all $g\in V(G)$ and $h\in V(H)$. The edge set of $G\boxtimes H$ ensures that $Q_{(g,h)}SQ_{(g',h')}=0$ for any $(g,h)\not\simeq_{G\boxtimes H}(g',h')$. The multiplicativity of the trace norm ensures that $\trnorm{Q_{(g,h)}SQ_{(g,h)}}=\trnorm{Q_gS_GQ_g}\trnorm{Q_hS_HQ_h}\geq 1$. Thus, $(S,(Q_{(g,h)}))$ is feasible for $O(G\boxtimes H)$, leading to $O(G\boxtimes H)\leq O(G)O(H)$.

To prove $O(G\boxtimes H)\geq O(G)O(H)$, take a feasible solution $(S,(Q_{(g,h)}))$ for $O(G\boxtimes H)$. For each $g\in V(G)$, let $Q_g$ be the projection onto $\sum_{h\in V(H)}\ran Q_{(g,h)}$. For each $g\in V(G)$, $(Q_gSQ_g,(Q_{(g,h)})_{h\in V(H)})$ is feasible for $O(H)$, since $Q_gQ_{(g,h)}=Q_{(g,h)}$ for any $h\in V(H)$. Thus, $O(H)\leq \trnorm{Q_gSQ_g}$ for any $g\in V(G)$. Meanwhile, for any $g\not\simeq_G g'$, $Q_gSQ_{g'}=0$ since $(g,h)\not\simeq_{G\boxtimes H}(g',h')$ and $Q_g$ is supported on the span of $\ran Q_{(g,h)}$ for all $h\in V(H)$. By~\eqref{eq:bbar-fraction}, we have $O(G)\leq \trnorm{S}/(\min_{g\in V(G)}\trnorm{Q_gSQ_g})$. Thus, $O(H)O(G)\leq\trnorm{S}$ whenever $(S,(Q_{(g,h)}))$ is feasible for $O(G\boxtimes H)$. This concludes the proof.
\end{IEEEproof}

The $\leq_*$-monotonicity and multiplicativity of $O(G)$ almost imply that $O(G)$ is an upper bound on $\Theta_*(G)$. For this, we are left to examine the value of $O(\overline{K}_m)$ for $m\in\N$. Before this, we prove a trace inequality which will be used in the following proofs.

\begin{lemma}
\label{lem:trace}
Let $S=S^{\dagger}\in M(d,\C)$ be a Hermitian matrix and $0\leq X_i\leq I_d$ for $i\in[m]$.
If $X_iSX_j=0$ for $i\ne j$, then
\begin{align}
 \sum_{i=1}^m\Tr(X_iS)
 &\leq \sum_{i=1}^m\Tr\!\left[(X_i^{1/2}SX_i^{1/2})_+\right]
 \leq \Tr S_+ .
 \label{eq:trace-lemma}
\end{align}
\end{lemma}

\begin{IEEEproof}
Set $A_i=X_i^{1/2}SX_i^{1/2}$. By cyclicity of the trace,
$\Tr(X_iS)=\Tr A_i=\Tr\bigl((A_i)_+\bigr)-\Tr\bigl((A_i)_-\bigr)\leq\Tr\bigl((A_i)_+\bigr)$.
Summing over $i$ gives the first inequality.

For each $i$, let $r_i$ be the number of positive eigenvalues of $A_i$,
counted with multiplicity. Choose orthonormal eigenvectors $v_{i,a}$
with $A_i v_{i,a}=\lambda_{i,a}v_{i,a}$ and $\lambda_{i,a}>0$ for $a\in[r_i]$. Put $u_{i,a}=X_i^{1/2}v_{i,a}$.
Since $X_i\leq I_d$, we have $\lVert u_{i,a}\rVert_2\leq1$.

For $i\ne j$, the condition $X_iSX_j=0$ makes $\ran X_i$
and $\ran X_j$ orthogonal with respect to $S$. Since $\ran X_i^{1/2} =\ran X_i$, $u_{i,a}^{\dagger}Su_{j,b}=0$ for $i\ne j$.
Within $\ran X_i$, $u_{i,a}^{\dagger}Su_{i,b}=v_{i,a}^{\dagger}A_i v_{i,b}$.
Together, these identities give
\[
 u_{i,a}^{\dagger}Su_{j,b}=\lambda_{i,a}\,\delta_{ij}\delta_{ab}.
\]
Thus the $u_{i,a}$ are linearly independent, and $S$ is positive definite on their span.

Order the index pairs $(i,a)$ lexicographically and apply ordinary
Gram--Schmidt in that order. Let $w_{i,a}$ be the projection
of $u_{i,a}$ onto the span of the preceding vectors and let
$q_{i,a}=(u_{i,a}-w_{i,a})/\lVert u_{i,a}-w_{i,a}\rVert_2$.
Then $u_{i,a}^{\dagger}Sw_{i,a}=0$, $w_{i,a}^{\dagger}Sw_{i,a}\geq0$, and
$0<\lVert u_{i,a}-w_{i,a}\rVert_2\leq\lVert u_{i,a}\rVert_2\leq1$. Hence
\[
 q_{i,a}^{\dagger}Sq_{i,a}
 =\frac{\lambda_{i,a}+w_{i,a}^{\dagger}Sw_{i,a}}
        {\lVert u_{i,a}-w_{i,a}\rVert_2^2}
 \geq\lambda_{i,a}.
\]

Write $r=\sum_{i=1}^m r_i$. If $r=0$, the second inequality is
immediate. Otherwise, order the eigenvalues of $S$ as
$\mu_1\geq\cdots\geq\mu_d$. Applying Ky Fan's maximum
principle~\cite[Thm.~1]{fan1949weyl} to the $r$ orthonormal vectors
$q_{i,a}$ gives
\begin{align*}
 \sum_{i=1}^m\Tr\bigl((A_i)_+\bigr)&=\sum_{i=1}^m\sum_{a=1}^{r_i}\lambda_{i,a}
 \leq \sum_{i=1}^m\sum_{a=1}^{r_i} q_{i,a}^{\dagger}Sq_{i,a}\leq \sum_{k=1}^r\mu_k \leq \Tr S_+ .
\end{align*}
\end{IEEEproof}

We show that $O(\overline{K}_m)=m$ for any $m\in\N$ by establishing the additivity of $O(G)$ under disjoint union.
\begin{proposition}\label{cor:O-edgeless}\label{prop:OGadditivity}
For any graphs $G$ and $H$ and every $m\in\N$, we have $O(G\sqcup H)=O(G)+O(H)$ and $O(\overline{K}_m)=m$.
\end{proposition}

\begin{IEEEproof}
We first prove additivity. Take feasible pairs $(S_G,(Q_g)_{g\in V(G)})$ and
$(S_H,(Q_h)_{h\in V(H)})$ in~\eqref{eq:single-letter} for $G$ and $H$.
For $G\sqcup H$, set $S=S_G\oplus S_H$ and use the projections
$Q_g\oplus 0$ for $g\in V(G)$ and $0\oplus Q_h$ for $h\in V(H)$.
For $g,g'\in V(G)$ and $h,h'\in V(H)$, we have
\begin{align*}
 (Q_g\oplus 0)S(Q_{g'}\oplus 0)&=(Q_gS_GQ_{g'})\oplus 0,\\
 (0\oplus Q_h)S(0\oplus Q_{h'})&=0\oplus(Q_hS_HQ_{h'}),\\
 (Q_g\oplus 0)S(0\oplus Q_h)&=0.
\end{align*}
The first two identities give zero for nonadjacent pairs in $G$ or
$H$. Setting $g'=g$ and $h'=h$ gives trace norms at least $1$ because
adjoining a zero block preserves the trace norm. The last identity
and its adjoint give zero for pairs with one vertex in each graph.
Thus the chosen matrices are feasible for $G\sqcup H$, and
$\trnorm{S}=\trnorm{S_G}+\trnorm{S_H}$.
Taking the infimum gives $O(G\sqcup H)\leq O(G)+O(H)$.

Conversely, take a feasible pair $(S,(Q_v)_{v\in V(G\sqcup H)})$
in~\eqref{eq:single-letter} for $G\sqcup H$. For $J\in\{G,H\}$, let
$R_J$ be the projection onto the span of the ranges of
$(Q_v)_{v\in V(J)}$ and set $T_J=R_JSR_J$. Since $R_JQ_v=Q_vR_J=Q_v$
for $v\in V(J)$, we have $Q_vT_JQ_{v'}=Q_vSQ_{v'}$ for all $v,v'\in V(J)$.
Thus $(T_J,(Q_v)_{v\in V(J)})$ is feasible for $J$.

Every pair $g\in V(G)$ and $h\in V(H)$ is nonadjacent in $G\sqcup H$,
so $Q_gSQ_h=0$. Extending the identity $x^\dagger Sy=0$ from
$x\in\ran Q_g$ and $y\in\ran Q_h$ to the two spans gives
$R_GSR_H=0$. Since $S$ is Hermitian, we also have $R_HSR_G=0$.
To bound $\trnorm{T_G}+\trnorm{T_H}$, apply
\cref{lem:trace} with $X_1=R_G$ and $X_2=R_H$. Since $R_J^{1/2}=R_J$,
applying the lemma to $S$ and $-S$ gives
\begin{align*}
 \Tr[(T_G)_+]+\Tr[(T_H)_+]\leq\Tr S_+,~\Tr[(T_G)_-]+\Tr[(T_H)_-]\leq\Tr S_-,
\end{align*}
where we used $(-T_J)_+=(T_J)_-$. Adding these inequalities and using
$\trnorm{T_J}=\Tr[(T_J)_+]+\Tr[(T_J)_-]$ gives
\[
 O(G)+O(H)\leq \trnorm{T_G}+\trnorm{T_H}
 \leq \Tr S_+ + \Tr S_- = \trnorm{S}.
\]
Taking the infimum over feasible pairs for $G\sqcup H$ proves
$O(G)+O(H)\leq O(G\sqcup H)$, and hence $O(G\sqcup H)=O(G)+O(H)$.

For normalization, every feasible pair $(S,Q)$ for $\overline{K}_1$
in~\eqref{eq:bbar-fraction} satisfies $\trnorm{QSQ}\leq\trnorm{S}$
(\cref{sec:preliminaries}), so $O(\overline{K}_1)\geq 1$, while taking
$S=Q=1$ attains equality. Hence $O(\overline{K}_1)=1$. Since
$\overline{K}_m$ is the disjoint union of $m$ copies of $\overline{K}_1$,
additivity yields $O(\overline{K}_m)=m$ for every $m\in\N$.
\end{IEEEproof}
Combining \cref{thm:EA cohomomorphism of O(G),prop:O multiplicative,cor:O-edgeless}, we have obtained an upper bound on $\Theta_*(G)$.
\begin{theorem}\label{thm:O-upper-bound}
For every graph $G$, $\Theta_*(G)\leq O(G)$.
\end{theorem}
\begin{IEEEproof}
For any $n\in\N$, let $\alpha_*(G^{\boxtimes n})=m(n)$. Thus, we have
$\overline{K}_{m(n)}\leq_*G^{\boxtimes n}$ and
\[
 m(n)=O(\overline{K}_{m(n)})\leq O(G^{\boxtimes n})=O(G)^n.
\]
Taking $n$th roots of $m(n)$ and letting $n$ go to infinity, we have $\Theta_*(G)\leq O(G)$.
\end{IEEEproof}

The complex fractional Haemers bound $\mathcal H_f^\C(G)$ 
was first introduced by Blasiak~\cite{blasiak2013graph}; Bukh and Cox showed that the fractional Haemers bound is also incomparable with the Lov\'asz theta function, and can be used to upper bound the Shannon capacities of graphs~\cite{bukh2018fractional}. 
In particular, Bukh and Cox~\cite[Prop.~7]{bukh2018fractional} showed that
\[
 \mathcal H_f^\C(G)
 =\inf_F\max_{g\in V(G)}\frac{\rk F}{\rk(F_{gg})},
\]
where the infimum ranges over complex block fitting matrices $F=[F_{gg'}]_{g,g'\in V(G)}$ of $G$
 with arbitrary block sizes
$d_g\in\N$, $F_{gg'}\in\C^{d_g\times d_{g'}}$, positive-rank
diagonal blocks, and $F_{gg'}=0$ whenever $g\not\simeq_G g'$.
We recover $\mathcal H_f^\C(G)$ by replacing the trace norms
in~\eqref{eq:bbar-fraction} by ranks.
\begin{proposition}
\label{thm:rank-endpoint}
For every graph $G$, 
\begin{equation}
 \mathcal H_f^{\C}(G)=\inf_{S,(Q_g)} \max_{g\in V(G)} 
       \frac{\rk S}{\rk(Q_gSQ_g)},
 \label{eq:rank-endpoint}
\end{equation}
where the infimum ranges over finite-dimensional Hermitian matrices $S$
and projections $(Q_g)_{g\in V(G)}$ satisfying $Q_gSQ_{g'}=0$
whenever $g\not\simeq_G g'$ and $\rk(Q_gSQ_g)>0$ for every $g\in V(G)$.
\end{proposition}

\begin{IEEEproof}
Given a feasible pair $(S,(Q_g))$ in~\eqref{eq:rank-endpoint}, let $W$ be
the block row with blocks $Q_g$. Then $F=W^\dagger SW$ has blocks
$F_{gg'}=Q_gSQ_{g'}$ and rank at most $\rk S$. Since the blocks on
nonedges vanish, Bukh and Cox's characterization gives
\begin{align*}
 \mathcal H_f^\C(G)
 &\leq \frac{\rk F}{\min_{g\in V(G)}\rk(F_{gg})}\leq \frac{\rk S}{\min_{g\in V(G)}\rk(Q_gSQ_g)}.
\end{align*}
Taking the infimum shows that $\mathcal H_f^\C(G)$ is at most the
right-hand side of~\eqref{eq:rank-endpoint}.

Conversely, let $F=[F_{gg'}]_{g,g'\in V(G)}$ be any complex block fitting
matrix of $G$ with block sizes $(d_g)_{g\in V(G)}$ and positive-rank
diagonal blocks, and let $E_g$ be the coordinate projection onto the
block indexed by $g$. Take $S=\begin{pmatrix}0&F\\ F^\dagger&0\end{pmatrix}$ and $Q_g=E_g\oplus E_g$.
For a nonedge $g\not\simeq_G g'$, both $F_{gg'}$ and $F_{g'g}$ vanish,
so $Q_gSQ_{g'}=0$. On $\ran Q_g$, the compression $Q_gSQ_g$ has
off-diagonal blocks $F_{gg}$ and $F_{gg}^\dagger$ and zero diagonal
blocks, so $\rk(Q_gSQ_g)=2\rk(F_{gg})>0$. The range of $S$ is
$\ran F\oplus\ran F^\dagger$, giving $\rk S=2\rk F$. Therefore the ratio
in~\eqref{eq:rank-endpoint} equals $\max_{g\in V(G)}\rk F/\rk(F_{gg})$.
Taking the infimum over $F$ gives the reverse inequality
in~\eqref{eq:rank-endpoint}.
\end{IEEEproof}

\section{Separating the entanglement-assisted Shannon capacities from the Lov\'asz theta function}\label{sec:separating_the_entanglement_assisted_shannon_capacities_with_the_lov_asz_theta_function}

In this section, we explicitly construct graphs $G$ for which $O(G)<\vartheta(G)$. Combined with~\cref{thm:O-upper-bound}, this shows that $\Theta_*(G)$ can be strictly smaller than $\vartheta(G)$.
For this, we introduce an upper bound on $O(G)$ using fitting matrices of $G$~\cite[Sec.~II]{bukh2018fractional}. Over a field $\F$, a matrix $F\in M(|V(G)|,\F)$ indexed by $V(G)$ \emph{fits} $G$ if $F_{g,g}\neq 0$ for each vertex $g\in V(G)$ and $F_{g,g'}=0$ whenever $g\not\simeq_G g'$; minimizing $\rk(F)$ over all such matrices gives the Haemers bound~\cite{haemers1979some}. Below we restrict to Hermitian fitting matrices $F\in M(|V(G)|,\C)$ normalized so that $F_{g,g}=1$ for every $g\in V(G)$.
\begin{proposition}
\label{cor:scalar}
Let $F$ be a Hermitian fitting matrix for $G$. Then
\begin{align}
 O(G)&\leq \rk(F)\max_{g\in V(G)} |F|_{g,g},\label{eq:sign}\\
 O(G)&\leq
   \left(\max_{g\in V(G)} (|F|^{1/2})_{g,g}\right)\Tr |F|^{1/2}.
 \label{eq:sqrt}
\end{align}
\end{proposition}

\begin{IEEEproof}
Let $P_+$ and $P_-$ be the projections onto the subspaces spanned by the eigenvectors of $F$ with respect to the positive and negative eigenvalues, respectively. Both projections commute with $|F|$, so $F=(P_+-P_-)|F|$ and $F_\pm^{1/2}=P_\pm|F|^{1/2}P_\pm$. Thus
 \begin{equation}\label{eq:factorization of F}
 F=|F|^{1/2}(P_+-P_-)|F|^{1/2}
  =|F|^{1/4}\bigl(F_+^{1/2}-F_-^{1/2}\bigr)|F|^{1/4}.
 \end{equation}
Both factorizations have the form $F=K^\dagger SK$ with $S$ Hermitian. In either case, let $u_g=Ke_g$ be the $g$th column of $K$, where $e_g$ is the standard basis vector indexed by $g$. We have
\[
  F_{g,g'}=e_g^\dagger Fe_{g'}=e_g^\dagger K^\dagger SKe_{g'}=u_g^\dagger S u_{g'}
\]
for any $g,g'\in V(G)$. Note that $u_g\neq 0$ since $F_{g,g}=1$. Let $Q_g$ be the projection onto the span of $u_g$ for any $g\in V(G)$, that is, $Q_g=u_gu_g^\dagger/\|u_g\|_2^2$. Moreover, 
\[
Q_gSQ_{g'}=\frac{u_g^\dagger Su_{g'}}{\|u_g\|_2^2\|u_{g'}\|_2^2}u_gu_{g'}^\dagger=\frac{F_{g,g'}}{\|u_g\|_2^2\|u_{g'}\|_2^2}u_gu_{g'}^\dagger.
\]
Thus $Q_gSQ_{g'}=0$ whenever $g\not\simeq_G g'$ and $\trnorm{Q_gSQ_g}=1/\|u_g\|_2^2$. Hence, $(S,(Q_g)_{g\in V(G)})$ is feasible for $O(G)$ in the form of~\eqref{eq:bbar-fraction}, which gives
\begin{align*}
  O(G)&\leq \trnorm{S}\max_{g\in V(G)}\|u_g\|_2^2
  =\trnorm{S}\max_{g\in V(G)}\|Ke_g\|_2^2\\
  &=\trnorm S\max_{g\in V(G)} (K^\dagger K)_{g,g}.
\end{align*}

The first factorization in~\eqref{eq:factorization of F} gives $\trnorm S=\rk(F)$ and $K^\dagger K=|F|$,
leading to~\eqref{eq:sign}. The second factorization in~\eqref{eq:factorization of F} gives $\trnorm S=\Tr|F|^{1/2}$ and
$K^\dagger K=|F|^{1/2}$, leading to~\eqref{eq:sqrt}.
\end{IEEEproof}

The fitting matrix bound in~\cref{cor:scalar} makes it possible to evaluate $O(G)$ on (strongly) regular graphs.
We consider the following strongly regular graphs:
\begin{itemize}
  \item The McLaughlin graph $M$~\cite{mclaughlin1969simple}, which is the unique strongly regular graph with parameters $(275, 112, 30, 56)$ and spectrum $(112^{(1)},2^{(252)},(-28)^{(22)})$.
  \item The point graphs $G_q$ of the
classical generalized quadrangles $Q^-(5,q)$,
where $q\geq 3$ is a prime power~\cite[Sec.~7(d)]{bose1963strongly}, \cite[App., Sec.~11.1]{tits1959trialite}.
\end{itemize}
Haemers~\cite[p.~270]{haemers1981upper} showed that for a strongly regular graph $G$,
\begin{equation}\label{eq: Haemers theta}
  \vartheta(G)=\frac{-n\lambda_n(G)}{k-\lambda_n(G)},
\end{equation}
where $n$ is the number of vertices in $G$, $k$ is the valency of $G$ and $\lambda_n(G)$ is the smallest eigenvalue of the adjacency matrix $A$ of $G$ (see also~\cite[Sec.~3.7.1]{brouwer2012spectra}). In particular, for any prime power $q\geq 3$, $\vartheta(G_q)=q^3+1$~\cite{haemers1981upper}. For the McLaughlin graph $M$, we have $n=275$, $k=112$ and $\lambda_n(M)=-28$; thus $\vartheta(M)=55$.

We use~\cref{cor:scalar} to show that $\Theta_*(M)$ and $\Theta_*(G_q)$ are strictly smaller than $\vartheta(M)$ and $\vartheta(G_q)$.

\begin{theorem}
\label{thm:examples}
Let $M$ be the McLaughlin graph and $G_q$ be the point graph of the classical generalized
quadrangle $Q^-(5,q)$, where $q\geq3$ is a prime power. Then
\begin{align}
 \Theta_*(M)&\leq O(M)\leq\frac{133+4\sqrt{33}}5
                  <55=\vartheta(M), \label{eq:mcl}\\
 \Theta_*(G_q)&\leq O(G_q)\leq
  \frac{\bigl(1+q\sqrt{q(q^2-q+1)}\bigr)^2}{q^2-1}<q^3+1=\vartheta(G_q).
\label{eq:gq}
\end{align}
\end{theorem}

\begin{IEEEproof}
For the McLaughlin graph $M$, let $A(M)\in M(275,\C)$ be its adjacency matrix, whose eigenvalues are $112$, $2$ and $-28$ with multiplicities $1$, $252$ and $22$, respectively. Let $F=I-A(M)/2\in M(275,\C)$. Then $F$ is a Hermitian fitting matrix of $M$ due to the structure of the adjacency matrix $A(M)$. Meanwhile, the nonzero eigenvalues of $F$ are $-55$ and $15$ with multiplicities $1$ and $22$. In particular, the eigenvector of $-55$ is the all-one vector. Let $J_d$ be the all-one matrix in $M(d,\C)$. This gives the decomposition $F=-55J_{275}/275+15P_{+}$, where $P_{+}$ is the projection onto the eigenspace of eigenvalue $15$. 

Since $F_{g,g}=1$ and $(J_{275})_{g,g}=1$, we know that $(P_{+})_{g,g}=22/275$ for any $g\in V(M)$. Meanwhile, $|F|^{1/2}=\sqrt{55}J_{275}/275+\sqrt{15}P_{+}$. Thus 
\begin{align*}
  \max_{g\in V(M)}(|F|^{1/2})_{g,g}&=\frac{\sqrt{55}+22\sqrt{15}}{275},~\Tr(|F|^{1/2})=\sqrt{55}+22\sqrt{15}.
\end{align*}
Applying the bound~\eqref{eq:sqrt} in~\cref{cor:scalar}, this gives 
\[
O(M)\leq\frac{(\sqrt{55}+22\sqrt{15})^2}{275}=\frac{133+4\sqrt{33}}{5}<55=\vartheta(M).
\]

For the point graph $G_q$, let $N=(q+1)(q^3+1)$ and let $A(G_q)\in M(N,\C)$ be its adjacency
matrix. The strongly regular parameters of $G_q$ are $(N,q(q^2+1),q-1,q^2+1)$, where $q\geq 3$ is a prime power~\cite[Sec.~7(d)]{bose1963strongly}.
The eigenvalues of $G_q$ are $q(q^2+1)$, $q-1$ and $-(q^2+1)$ with multiplicities $1$, $q^2(q^2+1)$ and $q(q^2-q+1)$. The eigenvector of $q(q^2+1)$ is the all-one vector.

Let $F_q=I-A(G_q)/(q-1)\in M(N,\C)$ be a Hermitian fitting
matrix of $G_q$ for any prime power $q\geq 3$. Its nonzero eigenvalues are $-(q^3+1)/(q-1)$ and $q(q+1)/(q-1)$ with
multiplicities $1$ and $q(q^2-q+1)$, respectively. The eigenvector of $-(q^3+1)/(q-1)$ is the all-one vector. Then we can decompose
\[
 F_q=-\frac{q^3+1}{q-1}\frac{J_N}{N}+\frac{q(q+1)}{q-1}P_{+},
\]
where $P_{+}$ is the projection onto the eigenspace of eigenvalue $q(q+1)/(q-1)$.

Repeating the same derivation as above, we obtain
\[
 \begin{aligned}
  \max_{g\in V(G_q)} (|F_q|^{1/2})_{g,g}
  &=\frac{1+q\sqrt{q(q^2-q+1)}}{(q+1)\sqrt{(q-1)(q^3+1)}},\\
  \Tr(|F_q|^{1/2})
  &=\sqrt{\frac{q^3+1}{q-1}}\bigl(1+q\sqrt{q(q^2-q+1)}\bigr).
 \end{aligned}
\]
Applying~\eqref{eq:sqrt} in~\cref{cor:scalar}, we obtain
\[
 O(G_q)
 \leq \frac{\bigl(1+q\sqrt{q(q^2-q+1)}\bigr)^2}{q^2-1}.
\]
Comparing this with the Lov\'asz theta value $\vartheta(G_q)=q^3+1$ and using $2q\sqrt{q(q^2-q+1)}\leq q^3+q$ (since $(q^3+q)^2-4q^3(q^2-q+1)=q^2(q-1)^4\geq0$), we obtain
\[
  \vartheta(G_q)-O(G_q)\geq \frac{q^3(q-3)+(q-2)(q+1)}{q^2-1}>0
\]
when $q\geq 3$.
\end{IEEEproof}

With the McLaughlin graph, we can also prove that $\Theta_*(G)$ is supermultiplicative.
\begin{corollary}\label{cor:supermultiplicative Theta *}
Let $M$ be the McLaughlin graph and $\overline{M}$ be its complement graph. We have
\[
  \Theta_*(M\boxtimes \overline{M})=275>\Theta_*(M)\Theta_*(\overline{M}).
\]  
\end{corollary}
\begin{IEEEproof}
The diagonal
$\{(g,g):g\in V(M)\}$ forms an independent set in $M\boxtimes\overline M$, since
for two distinct diagonal vertices, one coordinate pair is nonadjacent
in its graph. Therefore $\Theta_*(M\boxtimes \overline M)\geq275$. On the other hand, we know that $\vartheta(M)=55$, and since $\overline{M}$ is strongly regular with $n=275$, $k=162$, and smallest eigenvalue $\lambda_n(\overline{M})=-3$, we obtain $\vartheta(\overline M)=5$ by~\eqref{eq: Haemers theta}. Thus 
\[
  275\leq\Theta_*(M\boxtimes \overline M)\leq\vartheta(M\boxtimes \overline M)=\vartheta(M)\vartheta(\overline M)=275.
\]
Moreover, we know that $\Theta_*(M)<55$ and $\Theta_*(\overline M)\leq 5$, which gives the desired bound.
\end{IEEEproof}
This example also shows that $O(\overline M)>\vartheta(\overline M)$: by $\Theta_*(M\boxtimes \overline M)=275$, we obtain $O(M)O(\overline M)\geq275$ by~\cref{prop:O multiplicative,thm:O-upper-bound}. Using the bound $O(M)\leq\frac{133+4\sqrt{33}}{5}$ from~\cref{thm:examples}, we obtain
\[
 O(\overline M)\geq \frac{1375}{133+4\sqrt{33}}
 >5=\vartheta(\overline M).
\]
Thus $O$ and $\vartheta$ are incomparable as graph parameters.

\section{An infinite family of upper bounds on $\Theta_*$}
\label{sec:an_infinite_family_of_upper_bounds_on_theta_}
For $1\leq p<\infty$, replacing the trace norms in~\eqref{eq:bbar-fraction}
by the $p$th powers of the Schatten $p$-norms~\eqref{eq:schatten p norm}
defines the graph parameter
\begin{equation}
 O_p(G):=\inf_{S=S^\dagger,\,(Q_g)}\max_{g\in V(G)}
           \frac{\|S\|_p^p}{\|Q_gSQ_g\|_p^p},
 \label{eq:op}
\end{equation}
where the infimum ranges over the same feasible pairs
$(S,(Q_g)_{g\in V(G)})$ as in~\eqref{eq:bbar-fraction} (note that
$\trnorm{Q_gSQ_g}>0$ is equivalent to $\|Q_gSQ_g\|_p>0$). In particular,
the feasible set does not depend on $p$, and $O_1(G)=O(G)$. 
Rescaling $S$ as in~\eqref{eq:single-letter} gives the equivalent
formulation
\begin{equation}
 \label{eq:single-letter p}
 \begin{aligned}
  O_p(G)=\inf \quad &\|S\|_p^p\\
  \text{s.t.}\quad & S=S^\dagger,~Q_g^2=Q_g=Q_g^\dagger~\forall\ g\in V(G),\\
  &Q_gSQ_{g'}=0 ~\forall\ g\not\simeq_G g',\\
  &\|Q_gSQ_g\|_p\geq1~\forall\ g\in V(G).
 \end{aligned}
\end{equation}
In the following, we prove that $O_p(G)$ shares the same properties as $O(G)$ for all $1<p<\infty$: $O_p(G)$ is multiplicative with respect to the strong graph product, additive with respect to the disjoint union, normalized on $\overline{K}_m$ and monotone with respect to the $\leq_*$-preorder. 

The multiplicativity follows directly from the proof of~\cref{prop:O multiplicative}.
\begin{corollary}
\label{prop:op-multiplicative}
For every $1\leq p<\infty$ and any graphs $G$ and $H$,
$O_p(G\boxtimes H)=O_p(G)O_p(H)$.
\end{corollary}
\begin{IEEEproof}
Given feasible pairs $(S_G,(Q_g))$ and $(S_H,(Q_h))$
in~\eqref{eq:single-letter p} for $G$ and $H$, respectively, the tensor
product $(S_G\otimes S_H,(Q_g\otimes Q_h))$ from the proof
of~\cref{prop:O multiplicative} is feasible for $G\boxtimes H$ since
$\|A\otimes B\|_p=\|A\|_p\|B\|_p$, giving
$O_p(G\boxtimes H)\leq O_p(G)O_p(H)$.

Conversely, for any feasible pair $(S,(Q_{(g,h)}))$
in~\eqref{eq:single-letter p} for $G\boxtimes H$, let $Q_g$ be the
projection onto $\sum_{h\in V(H)}\ran Q_{(g,h)}$ as in the proof
of~\cref{prop:O multiplicative}. Then
$(Q_gSQ_g,(Q_{(g,h)})_{h\in V(H)})$ is feasible for $H$, so
$O_p(H)\leq\|Q_gSQ_g\|_p^p$ for every $g\in V(G)$, while
$Q_gSQ_{g'}=0$ for $g\not\simeq_G g'$. By~\eqref{eq:op},
$O_p(G)\leq\|S\|_p^p/\min_{g\in V(G)}\|Q_gSQ_g\|_p^p$, which gives
$O_p(G)O_p(H)\leq\|S\|_p^p$ and hence
$O_p(G)O_p(H)\leq O_p(G\boxtimes H)$.
\end{IEEEproof}

To prove additivity under the disjoint union and normalization on $\overline{K}_m$, we extend~\cref{lem:trace} to Schatten $p$-norms.
\begin{lemma}
\label{lem:trace-p}
Let $1\leq p<\infty$, let $S\in M(d,\C)$ be Hermitian, and let
$0\leq X_i\leq I_d$ for $i\in[m]$ satisfy $X_iSX_j=0$ for all $i\neq j$.
Then
\begin{equation}
 \sum_{i=1}^m\bigl\|X_i^{1/2}SX_i^{1/2}\bigr\|_p^p\leq\|S\|_p^p.
 \label{eq:trace-lemma-p}
\end{equation}
\end{lemma}

\begin{IEEEproof}
For every $i\in[m]$, let $A_i=X_i^{1/2}SX_i^{1/2}$, and let $\lambda_{i,a}$, $a\in[r_i]$, be
the positive eigenvalues of $A_i$, counted with multiplicity. If
$\sum_{i=1}^m r_i=0$, then $\sum_{i=1}^m\Tr\bigl((A_i)_+^p\bigr)=0\leq\Tr S_+^p$.
Otherwise, the proof of~\cref{lem:trace} constructs orthonormal vectors
$q_{i,a}$ such that $q_{i,a}^\dagger Sq_{i,a}\geq\lambda_{i,a}$ for all
$i\in[m]$ and $a\in[r_i]$. Let $S=\sum_{k=1}^d\mu_k v_kv_k^\dagger$ be a
spectral decomposition of $S$. The
function $f(t)=(\max\{t,0\})^p$ is convex and nondecreasing on $\R$, so
for any unit vector $q=\sum_{k=1}^d c_kv_k$, Jensen's inequality gives
\[
 f(q^\dagger Sq)=f\Bigl(\sum_{k=1}^d|c_k|^2\mu_k\Bigr)
 \leq\sum_{k=1}^d|c_k|^2f(\mu_k)=q^\dagger S_+^pq.
\]
Combining this with the monotonicity of $f$ and applying Ky Fan's
maximum principle~\eqref{eq: ky fan maximum principle} to the PSD matrix
$S_+^p$ gives
\begin{align*}
 \sum_{i=1}^m\Tr\bigl((A_i)_+^p\bigr)&=\sum_{i,a}\lambda_{i,a}^p
 \leq\sum_{i,a}f\bigl(q_{i,a}^\dagger Sq_{i,a}\bigr)\leq\sum_{i,a}q_{i,a}^\dagger S_+^pq_{i,a}
 \leq\Tr S_+^p.
\end{align*}
Replacing $S$ with $-S$ gives
$\sum_{i=1}^m\Tr\bigl((A_i)_-^p\bigr)\leq\Tr S_-^p$, since
$(-A_i)_+=(A_i)_-$ and $(-S)_+=S_-$. Adding the two inequalities and
using $\|A\|_p^p=\Tr|A|^p=\Tr A_+^p+\Tr A_-^p$ 
proves~\eqref{eq:trace-lemma-p}.
\end{IEEEproof}

\begin{proposition}
\label{prop:op-additivity-normalization}
For every $1\leq p<\infty$, any graphs $G$ and $H$, and every $m\in\N$,
we have $O_p(G\sqcup H)=O_p(G)+O_p(H)$ and $O_p(\overline{K}_m)=m$.
\end{proposition}

\begin{IEEEproof}
For additivity, the direct-sum construction from the proof
of~\cref{prop:OGadditivity} gives $O_p(G\sqcup H)\leq O_p(G)+O_p(H)$,
since $\|A\oplus B\|_p^p=\|A\|_p^p+\|B\|_p^p$. Conversely, take a feasible pair
$(S,(Q_v)_{v\in V(G\sqcup H)})$ in~\eqref{eq:single-letter p} for
$G\sqcup H$, and define the projections $R_G,R_H$ and compressions
$T_G=R_GSR_G$, $T_H=R_HSR_H$ as in~\cref{prop:OGadditivity}. Then
$(T_G,(Q_g)_{g\in V(G)})$ and $(T_H,(Q_h)_{h\in V(H)})$ are feasible
for $G$ and $H$, respectively, and $R_GSR_H=0$. Applying~\cref{lem:trace-p}
with $X_1=R_G$ and $X_2=R_H$ yields
\[
 O_p(G)+O_p(H)\leq\|T_G\|_p^p+\|T_H\|_p^p\leq\|S\|_p^p,
\]
and taking the infimum proves $O_p(G\sqcup H)=O_p(G)+O_p(H)$.

To see $O_p(\overline{K}_m)=m$ for all $m\in\N$, note that every
feasible pair $(S,Q)$ for $\overline{K}_1$ in~\eqref{eq:op} satisfies
$\|QSQ\|_p\leq\|S\|_p$, so $O_p(\overline{K}_1)\geq1$. Choosing
$S=Q=1$ gives $O_p(\overline{K}_1)\leq1$. Since $\overline{K}_m$ is the
disjoint union of $m$ copies of $\overline{K}_1$, additivity yields
$O_p(\overline{K}_m)=m$.
\end{IEEEproof}

It remains to extend the $\leq_*$-monotonicity of $O(G)$
(cf.~\cref{thm:EA cohomomorphism of O(G)}) to $O_p(G)$.

\begin{proposition}
\label{prop:op-monotonicity}
For $1< p<\infty$ and any graphs $G$ and $H$ satisfying $G\leq_* H$,
we have $O_p(G)\leq O_p(H)$.
\end{proposition}

\begin{IEEEproof}
Fix $1<p<\infty$
and let $q\in(1,\infty)$ satisfy $1/p+1/q=1$. Since $G\leq_* H$, there exist an integer $d\in\N$, a positive definite density matrix $\rho\in M(d,\C)$, and PSD matrices $(\rho_g^h)_{g\in V(G),\,h\in V(H)}$ in $M(d,\C)$ satisfying (1) for every $g\in V(G)$, $\sum_{h\in V(H)}\rho_g^h=\rho$; and (2) if $g\not\simeq_G g'$ and $h\simeq_H h'$, $\rho_g^h\rho_{g'}^{h'}=0$.

As in the proof
of~\cref{thm:EA cohomomorphism of O(G)}, define
$E_g^h=\rho^{-1/2}\rho_g^h\rho^{-1/2}$, and also set
\[
 L_g^h=\rho^{1/(2q)}E_g^h\rho^{1/(2q)}
      =\rho^{-1/(2p)}\rho_g^h\rho^{-1/(2p)}.
\]
Recall that $\sum_{h\in V(H)}E_g^h=I_d$, $\Tr(\rho E_g^h)=\Tr\rho_g^h$,
and $\rho_g^h\rho_{g'}^{h'}=0$ whenever $g\not\simeq_G g'$ and
$h\simeq_H h'$.

Take a feasible pair $(S,(Q_h)_{h\in V(H)})$ in~\eqref{eq:single-letter p}
for $H$, with $S\in M(d',\C)$. Set $T=S\otimes\rho^{1/p}$, and for each
$g\in V(G)$, let $R_g$ be the projection onto
$\sum_{h\in V(H)}\ran Q_h\otimes\ran L_g^h$.
Let $g\not\simeq_G g'$ and $h,h'\in V(H)$. If
$h\not\simeq_H h'$, then $Q_hSQ_{h'}=0$. If $h\simeq_H h'$, then
\[
 L_g^h\rho^{1/p}L_{g'}^{h'}
 =\rho^{-1/(2p)}\rho_g^h\rho_{g'}^{h'}\rho^{-1/(2p)}=0.
\]
In both cases,
$(Q_h\otimes L_g^h)\,T\,(Q_{h'}\otimes L_{g'}^{h'})
=(Q_hSQ_{h'})\otimes(L_g^h\rho^{1/p}L_{g'}^{h'})=0$, so $x^\dagger Ty=0$
for all $x\in\ran Q_h\otimes\ran L_g^h$ and
$y\in\ran Q_{h'}\otimes\ran L_{g'}^{h'}$. Extending this identity to the
spans $\ran R_g$ and $\ran R_{g'}$ (as in the proof
of~\cref{prop:OGadditivity}) yields $R_gTR_{g'}=0$.

For each $h\in V(H)$, let
$P_{h,+}$ and $P_{h,-}$ be the positive and negative spectral
projections of $Q_hSQ_h$ as in the proof of~\cref{thm:EA cohomomorphism of O(G)}. Set
$J_h=P_{h,+}-P_{h,-}$ and define
\[
 B_h=\frac{J_h|Q_hSQ_h|^{p-1}}{\|Q_hSQ_h\|_p^{p-1}}.
\]
Then $B_h$ is Hermitian, $B_h=Q_hB_hQ_h=J_h|B_h|$, $\|B_h\|_q=1$, and
$\Tr(SB_h)=\Tr((Q_hSQ_h)B_h)=\|Q_hSQ_h\|_p\geq1$. On the strip
$\{z\in\C:0\leq\operatorname{Re}z\leq1\}$, define
\[
 Y_g(z)=\sum_{h\in V(H)}J_h|B_h|^{qz}\otimes\rho^{z/2}E_g^h\rho^{z/2},
\]
where $|B_h|^{qz}$ is defined via the spectral decomposition of $|B_h|$
by raising its nonzero eigenvalues to the power $qz$ and setting it to
zero on $\ker B_h$. Then $Y_g$ is bounded and continuous on this strip,
holomorphic in its interior, and satisfies
$Y_g(1/q)=\sum_{h\in V(H)}B_h\otimes L_g^h$.

For $t\in\R$, set $U_h(t)=J_h|B_h|^{iqt}$. Its nonzero eigenvalues have
modulus $1$, so $\|U_h(t)\|_\infty\leq1$. Moreover,
$I_{d'}\otimes\rho^{it/2}$ is unitary, and the linear map
$V:x\mapsto\bigl((I_{d'}\otimes(E_g^h)^{1/2})x\bigr)_{h\in V(H)}$
satisfies $V^\dagger V=I_{d'}\otimes\sum_{h\in V(H)}E_g^h=I_{d'd}$, so
$\|V\|_\infty=\|V^\dagger\|_\infty=1$. We can factor $Y_g(it)$ as
\[
 Y_g(it)=(I_{d'}\otimes\rho^{it/2})\,
 V^\dagger\Bigl(\bigoplus_{h\in V(H)}U_h(t)\otimes I_d\Bigr)V\,
 (I_{d'}\otimes\rho^{it/2}).
\]
Since the singular values of a direct sum are the union of those of its
blocks and $\|\cdot\|_\infty$ is multiplicative under tensor products
(\cref{sec:preliminaries}), we have
\[
 \Bigl\|\bigoplus_{h\in V(H)}U_h(t)\otimes I_d\Bigr\|_\infty
 =\max_{h\in V(H)}\|U_h(t)\|_\infty\leq1.
\]
Applying $\|LAR\|_\infty\leq\|L\|_\infty\|A\|_\infty\|R\|_\infty$
(\cref{sec:preliminaries}) twice gives $\|Y_g(it)\|_\infty\leq1$, since
$\|I_{d'}\otimes\rho^{it/2}\|_\infty=\|V\|_\infty=\|V^\dagger\|_\infty=1$.

Moreover, using $\rho^{1/2}E_g^h\rho^{1/2}=\rho_g^h$, we also have
\[
 Y_g(1+it)=\sum_{h\in V(H)}U_h(t)|B_h|^q\otimes
 \rho^{it/2}\rho_g^h\rho^{it/2}.
\]
By the triangle inequality and the multiplicativity of $\|\cdot\|_1$
under tensor products, we have
\[
 \|Y_g(1+it)\|_1
 \leq\sum_{h\in V(H)}\|U_h(t)|B_h|^q\|_1\|\rho^{it/2}\rho_g^h\rho^{it/2}\|_1.
\]
Using $\|LAR\|_1\leq\|L\|_\infty\|A\|_1\|R\|_\infty$ together with $\|U_h(t)\|_\infty\leq1$,
$\|\rho^{it/2}\|_\infty=1$, and $|B_h|^q,\rho_g^h\geq0$, we have
$\|U_h(t)|B_h|^q\|_1\leq\||B_h|^q\|_1=\|B_h\|_q^q=1$ and
$\|\rho^{it/2}\rho_g^h\rho^{it/2}\|_1\leq\|\rho_g^h\|_1=\Tr\rho_g^h$.
Hence
\[
 \|Y_g(1+it)\|_1\leq\sum_{h\in V(H)}\Tr\rho_g^h=\Tr\rho=1.
\]
Applying the Schatten norm interpolation~\cite[Thm.~2]{beigi2013sandwiched} to
$z\mapsto Y_g(1-z)$ (with weight proportional to the identity, exponents $p_0=1$ and $p_1=\infty$, and $\theta=1/p$, so that $1-\theta=1/q$ and $p_\theta=q$), we obtain 
\[
  \|Y_g(1/q)\|_q=\|\sum_{h\in V(H)}B_h\otimes L_g^h\|_q\leq1.
\]

Each term $B_h\otimes L_g^h$ is Hermitian with range contained in
$\ran Q_h\otimes\ran L_g^h\subseteq\ran R_g$, so
$Y_g(1/q)=R_gY_g(1/q)R_g$. By~\eqref{eq:trace duality}, we have
\begin{align*}
 \|R_gTR_g\|_p&\geq\Tr\bigl(TY_g(1/q)\bigr)
 =\sum_{h\in V(H)}\Tr(SB_h)\Tr(\rho^{1/p}L_g^h)=\sum_{h\in V(H)}\Tr(SB_h)\Tr\rho_g^h\geq1.
\end{align*}
Therefore $(T,(R_g)_{g\in V(G)})$ is feasible
in~\eqref{eq:single-letter p} for $G$. Moreover,
$\|T\|_p^p=\|S\|_p^p\Tr\rho=\|S\|_p^p$. Taking the infimum over feasible
pairs for $H$ gives $O_p(G)\leq O_p(H)$.
\end{IEEEproof}

\begin{corollary}
\label{cor:op-upper-bound}
For every $1\leq p<\infty$ and every graph $G$, $\Theta_*(G)\leq O_p(G)$.
\end{corollary}

\begin{IEEEproof}
The case $p=1$ is~\cref{thm:O-upper-bound}. For $1<p<\infty$, combining
\cref{prop:op-multiplicative,prop:op-additivity-normalization,prop:op-monotonicity}
and repeating the proof of~\cref{thm:O-upper-bound} with $O$ replaced by
$O_p$ yields $\Theta_*(G)\leq O_p(G)$.
\end{IEEEproof}



We now show that the parameters $O_p$ are not all equal. We first
compare different values of $p$.

\begin{lemma}
\label{lem:op-order}
For every graph $G$ and all $1\leq p<s<\infty$,
\begin{equation}
 O_s(G)\leq O_p(G)^{s/p}.
 \label{eq:op-order-comparison}
\end{equation}
\end{lemma}

\begin{IEEEproof}
Take a feasible pair $(S,(Q_g)_{g\in V(G)})$ for $O_p(G)$ in~\eqref{eq:op}. Rescaling
$S$, we may assume $\|S\|_p=1$. Let $S=S_+-S_-$; then $|S|=S_++S_-$. Set $B=|S|^{(1-p/s)/2}=S_+^{(1-p/s)/2}+S_-^{(1-p/s)/2}$ and $T=S_+^{p/s}-S_-^{p/s}$. Then $T$ is Hermitian with $|T|=|S|^{p/s}$, $S=BTB$,
$\|T\|_s^s=\Tr|S|^p=1$, and $\|B\|_r^r=\Tr|S|^p=1$ for $r=2ps/(s-p)$. Let $R_g$ be the projection onto $\ran(BQ_g)$ for every $g\in V(G)$, so
that $R_gBQ_g=BQ_g$. For $x=BQ_gx'$ and $y=BQ_{g'}y'$, we have
$x^\dagger Ty=x'^\dagger Q_gSQ_{g'}y'$; hence $Q_gSQ_{g'}=0$ implies
$R_gTR_{g'}=0$ whenever $g\not\simeq_G g'$.

Since $1/p=1/s+2/r$ and $\|BQ_g\|_r\leq\|B\|_r\|Q_g\|_\infty\leq1$, H\"older's inequality for Schatten norms
gives
\begin{align*}
 \|Q_gSQ_g\|_p
 &=\bigl\|(BQ_g)^\dagger(R_gTR_g)(BQ_g)\bigr\|_p\leq\|BQ_g\|_r^2\,\|R_gTR_g\|_s
 \leq\|R_gTR_g\|_s.
\end{align*}
In particular, $\|R_gTR_g\|_s>0$, so $(T,(R_g)_{g\in V(G)})$ is feasible
in~\eqref{eq:op}. Then we have
\begin{align*}
 O_s(G)\leq \max_{g\in V(G)}\frac{\|T\|_s^s}{\|R_gTR_g\|_s^s}
 &\leq\max_{g\in V(G)}\frac{1}{\|Q_gSQ_g\|_p^{s}}=\Bigl(\max_{g\in V(G)}\frac{\|S\|_p^p}{\|Q_gSQ_g\|_p^p}\Bigr)^{s/p}.
\end{align*}
Taking the infimum over feasible pairs $(S,(Q_g)_{g\in V(G)})$ for $O_p(G)$ in~\eqref{eq:op} proves~\eqref{eq:op-order-comparison}.
\end{IEEEproof}

We next show that, for large $p$, $O_p(G)$ cannot beat the Lov\'asz
theta function. We will use Lov\'asz's semidefinite programming
characterization for $\vartheta(G)$~\cite[Thm.~4]{lovasz1979shannon}:
\begin{equation}
 \label{eq:lovasz-sdp}
 \begin{aligned}
  \vartheta(G)=\max \quad &\Tr(J_{|V(G)|}Y)\\
  \text{s.t.}\quad &Y=Y^T\geq0,\ \Tr Y=1,\\
  &Y_{g,g'}=0\quad\forall\ \{g,g'\}\in E(G),
 \end{aligned}
\end{equation}
where the maximum ranges over $Y\in M(|V(G)|,\R)$ and $J_{|V(G)|}$ is the all-one matrix indexed by $V(G)$, so that
$\Tr(J_{|V(G)|}Y)=\sum_{g,g'\in V(G)}Y_{g,g'}$.

\begin{proposition}
\label{prop:op-large-p}
For every graph $G$ and every $p>2$,
\begin{equation}
 \vartheta(G)\leq O_p(G)+|V(G)|\sqrt{\frac{2}{p}}\,O_p(G)^{3/2}.
 \label{eq:op-large-p-finite}
\end{equation}
In particular, $\liminf_{p\to\infty}O_p(G)\geq\vartheta(G)$.
\end{proposition}

\begin{IEEEproof}
Fix $p>2$ and a feasible pair $(S,(Q_g)_{g\in V(G)})$
in~\eqref{eq:single-letter p}, so that $\|Q_gSQ_g\|_p\geq1$ for every
$g\in V(G)$ and $\|S\|_p\geq1$. Set $C=|S|^{p/2}/\|S\|_p^{p/2}$ and
$X_g=|Q_gSQ_g|^{p/2}$. Then $C,X_g\geq0$, $\|C\|_2^2=\Tr C^2=1$, and
$\|X_g\|_2^2=\Tr X_g^2=\|Q_gSQ_g\|_p^p\geq1$.

For each $g\in V(G)$, let $(u_{g,k})_k$ be an
orthonormal family of eigenvectors of $Q_gSQ_g$ with nonzero eigenvalues
$\lambda_{g,k}$ spanning $\ran(Q_gSQ_g)$. Since $u_{g,k}\in\ran Q_g$, we
have $u_{g,k}^\dagger Su_{g,k}=\lambda_{g,k}$. As in the proof
of~\cref{lem:trace-p}, applying Jensen's inequality for the convex
function $t\mapsto|t|^{p/2}$ to a spectral decomposition of $S$ gives
$u_{g,k}^\dagger|S|^{p/2}u_{g,k}\geq|\lambda_{g,k}|^{p/2}$. Since
$X_g=\sum_k|\lambda_{g,k}|^{p/2}u_{g,k}u_{g,k}^\dagger$, it follows that
\begin{equation}
 \Tr(CX_g)
 =\frac{\Tr(|S|^{p/2}X_g)}{\|S\|_p^{p/2}}
 \geq\frac{\sum_k|\lambda_{g,k}|^p}{\|S\|_p^{p/2}}
 =\frac{\|Q_gSQ_g\|_p^p}{\|S\|_p^{p/2}}.
 \label{eq:op-overlap}
\end{equation}

Meanwhile, since $\ran(Q_gSQ_g)\subseteq\ran Q_g$, we have
$Q_g|Q_gSQ_g|^\alpha=|Q_gSQ_g|^\alpha Q_g=|Q_gSQ_g|^\alpha$ for every
$\alpha>0$. Using $(I-Q_g)^2=I-Q_g$ and the identity
$\Tr(|Q_gSQ_g|^{p-2}SQ_gS)=\Tr(|Q_gSQ_g|^{p-2}(Q_gSQ_g)^2)=\|Q_gSQ_g\|_p^p$,
we obtain
\begin{align*}
 &\bigl\|(I-Q_g)S|Q_gSQ_g|^{(p-2)/2}\bigr\|_2^2=\Tr\bigl(|Q_gSQ_g|^{p-2}S^2\bigr)-\|Q_gSQ_g\|_p^p.
\end{align*}
Applying H\"older's inequality~\eqref{eq:trace duality} with exponents
$p/(p-2)$ and $p/2$ gives
\begin{align*}
 \Tr\bigl(|Q_gSQ_g|^{p-2}S^2\bigr)
 &\leq\bigl\||Q_gSQ_g|^{p-2}\bigr\|_{p/(p-2)}\|S^2\|_{p/2}=\|Q_gSQ_g\|_p^{p-2}\|S\|_p^2.
\end{align*}
Since $0<2/p<1$, concavity of $t\mapsto t^{2/p}$ on $[0,\infty)$ gives
$t^{2/p}-1\leq(2/p)(t-1)$ via its tangent line at $t=1$. Thus,
\begin{align*}
 \bigl\|(I-Q_g)S|Q_gSQ_g|^{(p-2)/2}\bigr\|_2^2&\leq\|Q_gSQ_g\|_p^p
   \left[\left(\frac{\|S\|_p^p}{\|Q_gSQ_g\|_p^p}\right)^{2/p}-1\right]\\
 &\leq\frac{2}{p}\bigl(\|S\|_p^p-\|Q_gSQ_g\|_p^p\bigr)
  \leq\frac{2}{p}\|S\|_p^p.
\end{align*}
Now let $g\not\simeq_G g'$. Since $Q_{g'}SQ_g=0$ and
$|Q_gSQ_g|^{(p-2)/2}=Q_g|Q_gSQ_g|^{(p-2)/2}$, it follows that
$Q_{g'}S|Q_gSQ_g|^{(p-2)/2}=0$. Writing $I=Q_g+(I-Q_g)$ and
substituting $Q_gS|Q_gSQ_g|^{(p-2)/2}=(Q_gSQ_g)|Q_gSQ_g|^{(p-2)/2}$
gives
\begin{align*}
 &Q_{g'}(Q_gSQ_g)|Q_gSQ_g|^{(p-2)/2}=-Q_{g'}(I-Q_g)S|Q_gSQ_g|^{(p-2)/2}.
\end{align*}
Applying $\|\cdot\|_2^2$ to the left-hand side gives
\begin{align*}
 \bigl\|Q_{g'}(Q_gSQ_g)|Q_gSQ_g|^{(p-2)/2}\bigr\|_2^2&=\Tr\bigl(|Q_gSQ_g|^{(p-2)/2}(Q_gSQ_g)Q_{g'}^2(Q_gSQ_g)|Q_gSQ_g|^{(p-2)/2}\bigr)\\
 &=\Tr\bigl(Q_{g'}|Q_gSQ_g|^p\bigr).
\end{align*}
On the right-hand side, since $\|LAR\|_2\leq\|L\|_\infty\|A\|_2\|R\|_\infty$ and $\|Q_{g'}\|_\infty\leq1$, we have 
\begin{align*}
 \Tr\bigl(Q_{g'}|Q_gSQ_g|^p\bigr)
 &=\bigl\|Q_{g'}(I-Q_g)S|Q_gSQ_g|^{(p-2)/2}\bigr\|_2^2\\
 &\leq\bigl\|(I-Q_g)S|Q_gSQ_g|^{(p-2)/2}\bigr\|_2^2\\
 &\leq\frac{2}{p}\|S\|_p^p.
\end{align*}
Since $X_{g'}=Q_{g'}X_{g'}$ and $X_g,X_{g'}\geq0$, we obtain
\begin{align}
 0\leq\Tr(X_gX_{g'})
 &=\Tr\bigl((Q_{g'}X_g)^\dagger X_{g'}\bigr)
  \leq\|Q_{g'}X_g\|_2\|X_{g'}\|_2\notag\\
 &=\sqrt{\Tr\bigl(Q_{g'}|Q_gSQ_g|^p\bigr)\,\|Q_{g'}SQ_{g'}\|_p^p}\notag\\
 &\leq\sqrt{\frac{2}{p}\,\|S\|_p^p\,\|Q_{g'}SQ_{g'}\|_p^p}.
 \label{eq:op-nonedge}
\end{align}

Let $Y\in M(|V(G)|,\R)$ attain the maximum
in~\eqref{eq:lovasz-sdp}, and write its spectral decomposition as
$Y=\sum_r y_ry_r^T$ with real vectors $y_r\in\R^{V(G)}$. For each
$g\in V(G)$, set $\widetilde{X}_g=X_g/\Tr(CX_g)$.
By~\eqref{eq:op-overlap} and $\|Q_gSQ_g\|_p\geq1$, we have
\[
 \Tr(\widetilde{X}_g^2)
 =\frac{\|Q_gSQ_g\|_p^p}{\Tr(CX_g)^2}
 \leq\frac{\|S\|_p^p}{\|Q_gSQ_g\|_p^p}
 \leq\|S\|_p^p.
\]
For $g\not\simeq_G g'$, \eqref{eq:op-overlap} and~\eqref{eq:op-nonedge}
similarly yield
\begin{align*}
 0\leq\Tr(\widetilde{X}_g\widetilde{X}_{g'})
 &\leq\sqrt{\frac{2}{p}}\,
     \frac{(\|S\|_p^p)^{3/2}}{\|Q_gSQ_g\|_p^p\,\|Q_{g'}SQ_{g'}\|_p^{p/2}}\leq\sqrt{\frac{2}{p}}\,(\|S\|_p^p)^{3/2}.
\end{align*}
For each $r$, define the Hermitian matrix
$H_r=\sum_{g\in V(G)}(y_r)_g\widetilde{X}_g$. Then
$\Tr(CH_r)=\sum_{g\in V(G)}(y_r)_g$ since $\Tr(C\widetilde{X}_g)=1$ for any $g\in V(G)$. Meanwhile,~\eqref{eq:trace duality} with
$\|C\|_2=1$ gives $\bigl(\Tr(CH_r)\bigr)^2\leq\Tr(H_r^2)$. Summing over
$r$ and using $Y_{g,g'}=0$ for $\{g,g'\}\in E(G)$, we obtain
\begin{align*}
 \vartheta(G)&=\sum_{g,g'\in V(G)}Y_{g,g'}
 =\sum_r\Bigl(\sum_{g\in V(G)}(y_r)_g\Bigr)^2=\sum_r\bigl(\Tr(CH_r)\bigr)^2\\
 &\leq\sum_r\Tr(H_r^2)=\sum_{g\in V(G)}Y_{g,g}\Tr(\widetilde{X}_g^2)
   +\sum_{g\not\simeq_G g'}Y_{g,g'}\Tr(\widetilde{X}_g\widetilde{X}_{g'}).
\end{align*}
Since $Y\geq0$, we have $Y_{g,g}\geq0$ and
$|Y_{g,g'}|\leq\sqrt{Y_{g,g}Y_{g',g'}}\leq(Y_{g,g}+Y_{g',g'})/2$, so
\begin{align*}
 \sum_{g\not\simeq_G g'}|Y_{g,g'}|\leq\sum_{g,g'\in V(G)}\frac{Y_{g,g}+Y_{g',g'}}{2}=|V(G)|\Tr Y=|V(G)|.
\end{align*}
Hence, using $\Tr Y=1$,
\[
 \vartheta(G)
 \leq\|S\|_p^p+|V(G)|\sqrt{\frac{2}{p}}\,(\|S\|_p^p)^{3/2}.
\]
Since $x\mapsto x+|V(G)|\sqrt{2/p}\,x^{3/2}$ is continuous and
increasing on $[0,\infty)$, taking the infimum over feasible pairs
in~\eqref{eq:single-letter p} proves~\eqref{eq:op-large-p-finite}.
Finally, taking $S=I_{|V(G)|}$ and $Q_g=e_ge_g^\dagger$
in~\eqref{eq:single-letter p} gives $O_p(G)\leq|V(G)|$, so
\eqref{eq:op-large-p-finite} yields
$O_p(G)\geq\vartheta(G)-|V(G)|^{5/2}\sqrt{2/p}$, whence
$\liminf_{p\to\infty}O_p(G)\geq\vartheta(G)$.
\end{IEEEproof}

\begin{theorem}
\label{thm:op-distinct}
Let $M$ be the McLaughlin graph. For every
$t\in[O(M),55)$, there exists $p\in[1,\infty)$ such that $O_p(M)=t$. In
particular, the family $(O_p)_{1\leq p<\infty}$ contains uncountably
many distinct graph parameters.
\end{theorem}

\begin{IEEEproof}
Fix a feasible pair $(S,(Q_g)_{g\in V(G)})$ in~\eqref{eq:op}.
By~\eqref{eq:schatten p norm}, for any matrix $A$, $\|A\|_p^p$ is a
finite sum of $p$th powers of its nonzero singular values; hence
$\max_{g\in V(G)}\|S\|_p^p/\|Q_gSQ_g\|_p^p$ is continuous in
$p\in[1,\infty)$.
Since the feasible set of~\eqref{eq:op} is independent of $p$, the
function $p\mapsto O_p(G)$ is a pointwise infimum of continuous
functions and is therefore upper semicontinuous on $[1,\infty)$ for
every graph $G$. Moreover, for $1\leq p<s$, \cref{lem:op-order} gives
$O_p(G)\geq O_s(G)^{p/s}$, so $\liminf_{p\uparrow s}O_p(G)\geq O_s(G)$
(since $O_s(G)\geq1$). Together with upper
semicontinuity, this shows that $p\mapsto O_p(G)$ is left-continuous at
every $s>1$.

By~\eqref{eq:mcl}, $O(M)=O_1(M)<55=\vartheta(M)$. The case $t=O_1(M)$ is
immediate, so let $t\in(O_1(M),55)$. The set
$P_t=\{p\in[1,\infty):O_p(M)\geq t\}$ is closed by upper semicontinuity,
bounded below by $1$, and nonempty by~\cref{prop:op-large-p}. Hence
$s=\min P_t$ exists and satisfies $O_s(M)\geq t$. Since $1\notin P_t$,
we have $s>1$ and $O_p(M)<t$ for all $p\in[1,s)$. Left-continuity at $s$
gives $O_s(M)\leq t$, and thus $O_s(M)=t$. Since $[O(M),55)$ is
uncountable, the parameters $O_p$ take uncountably many values on $M$.
\end{IEEEproof}

\vspace{2em}

\noindent\textbf{AI disclosure:} The main results of this paper were obtained during conversations with Large Language Models (LLMs) Chat-GPT 6.2 Astra and Sol. The author has independently verified all AI-assisted mathematical content and takes full responsibility for the results of the manuscript. Most of this paper was written by the author, with the assistance of LLMs on polishing and fixing grammatical issues.

\noindent\textbf{Note added:} During the preparation of these results, the author was contacted by Erald Cala, who independently derived the bound $O(G)$ and the separation results~\cite{informationcomposition2026release001}. Besides these, he also constructed graphs to show that $\Theta_*(G)$ is strictly superadditive.


\bibliographystyle{IEEEtran}
\bibliography{references}
\end{document}